\documentclass[11pt,a4paper]{article}
\input{glyphtounicode}\pdfgentounicode=1
\usepackage{amsmath,amssymb,graphicx,booktabs,tabularx,array}
\usepackage[margin=24mm]{geometry}
\usepackage[hidelinks]{hyperref}
\hypersetup{
  pdftitle={Lunar Electron-Reflection Barriers Across the Terminator and Their Dayside Dependence on Magnetic-Field Geometry},
  pdfauthor={Alazar Teka Gemechu and Hyun Jung Kim}
}
\title{Lunar Electron-Reflection Barriers Across the Terminator and Their Dayside Dependence on Magnetic-Field Geometry}
\author{Alazar Teka Gemechu and Hyun Jung Kim\\[5pt]
  \small Korea Advanced Institute of Science and Technology (KAIST), Daejeon, Republic of Korea\\
  \small Correspondence: Hyun Jung Kim, \href{mailto:hyunjung.kim1@kaist.ac.kr}{hyunjung.kim1@kaist.ac.kr}}
\date{}

\begin{document}
\maketitle
\begin{abstract}
Electron reflectometry infers lunar electrostatic barriers from energy-dependent loss cones, yet
retrieved values reflect spacecraft potential, local magnetic geometry, and observability as much as
surface charging. We reanalyze all 560 days of Lunar Prospector Electron Reflectometer data with a
negative-binomial likelihood on decoded count intervals, a coupled surface-electron beam, and a
three-point spacecraft-potential table ($S$). Across the archive, 62.3\% of acquisitions yield
bounded estimates (95.0\% of analyzed). In the solar wind, keeping the spacecraft sunlit in
cross-Sun fields isolates an 18.2 V deepening at 100--$112^{\circ}$ footpoint solar zenith angle
(83\% of 246 days), or 13.2 V with upgoing viewing held away from the Sun (78\% of 204 days). In
shadow, spacecraft-relative medians sit near $-41$ V at 120--$140^{\circ}$, split by $\sim 50$ V
between spectra with and without a declared surface beam. On the dayside, the apparent barrier
shifts with local magnetic geometry: high approach rates, which coincide there with grazing
incidence, read 11.1 V deeper than low rates (89\% of 173 days, Sun-side viewing excluded), and
cross-Sun fields read 8.5 V deeper than Sun-aligned fields at restricted approach rate (80\% of 128
days); raw count ratios show the same inward shift. A zero-barrier moving-obstacle model with a
fixed field ratio is consistent with the highest-approach-rate group ($-19.8$ vs. $-22.9$ V) within
uncertainty, but reads 8.0--10.5 V shallower than paired observations below 1000 $\mathrm{km\
s^{-1}}$, and its predicted wind-speed dependence is not detected. Over strong mapped crustal fields
($\ge 50$ nT), bounded estimates among nominally connected acquisitions drop from 95\% to 69\%.
\end{abstract}

\section*{Key Points}
\begin{itemize}
\item Keeping the spacecraft sunlit in cross-Sun fields isolates a 13--18 V solar-wind barrier drop at
100--112 deg (mostly 100 km orbit).
\item Dayside barriers vary with local magnetic geometry; moving-obstacle reflection explains only part,
leaving a gap near 10 V.
\item Strong mapped crustal fields (50 nT and above) limit electron reflectometry, cutting bounded-barrier
yield from 95\% to 69\%.
\end{itemize}

\section*{Plain Language Summary}
Electrons moving toward the Moon can be turned back either by magnetic fields or by an electrical
barrier near the lunar surface. Because Lunar Prospector measured electron energies relative to
itself, and the spacecraft also charges up in space, we have to separate sunlight at the spacecraft
from sunlight where the magnetic field meets the Moon. Using all 560 days of Lunar Prospector
observations, we track this electrical barrier across the lunar day--night boundary while keeping
the spacecraft sunlit and the magnetic-field orientation steady. Once the point where the field
meets the surface passes beyond 100 degrees from the Sun, the barrier deepens by 13 to 18 volts,
depending on which way the instrument faces relative to the Sun. On the sunlit dayside, the apparent
barrier also shifts strongly with how the local magnetic field meets the surface. Solar-wind motion
past the Moon explains part of that pattern, but leaves a gap of about 10 volts, and the
observations do not show the dependence on wind speed that this explanation predicts. Over strong
lunar crustal magnetic fields, far fewer measurements can constrain a barrier at all.

\noindent\textbf{Keywords:} lunar surface charging; Lunar Prospector; electron reflectometry; lunar terminator; magnetic-field geometry; lunar crustal magnetic fields.

\section{Introduction}\label{sec:1}

Because the Moon has no dense atmosphere to shield it from the surrounding plasma, its exposed
regolith settles into a dynamic electrostatic equilibrium governed by solar ultraviolet
photoemission, ambient electron and ion collection, and secondary and backscattered electron
emission---a balance that shifts with both solar illumination and the surrounding plasma environment
(Manka, 1973; Whipple, 1981).

Feldman et al. (1983) showed that the magnetic fields and electric potentials on the lunar surface
could create return trajectories for charged particles that carry information about the ambient
surface conditions. Halekas et al. (2002) applied that combined magnetic-mirroring and
electrostatic-reflection relation to Lunar Prospector Electron Reflectometer (ER) data, reporting
energy-dependent loss cones and upward surface-electron beams with a mean nightside potential near
$-35$ V relative to the spacecraft. Halekas et al. (2008) later extended the method to selected
magnetotail and solar-wind/wake intervals, reporting negative charging starting near
75--$90^{\circ}$ solar zenith angle and deepening into a wake trough, with a sensitivity threshold
near 20 V in their reduction.

Current-balance models similarly predict negative charging near the terminator as declining
photoemission yields to ambient electron collection (Stubbs et al., 2014), and ARTEMIS observations
later also mapped field-aligned wake potential drops independently at higher altitudes (Xu et al.,
2019).

On the sunlit dayside, Halekas, Poppe, Delory, et al. (2012) showed that in the solar wind, electron
reflection in the frame moving with the interplanetary magnetic field accounts for some of the
observed energy dependence of the loss cone. Across 4,902 selected observations, however, comparing
upstream parameters---including field-to-flow and field-to-surface-normal angles---across
upward-flux event classes showed no significant differences in loss-cone characteristics (their
Sections 2.2 and 2.5).

Separately, kinetic models of photoemissive surfaces admit nonmonotonic plasma sheaths where a
negative potential minimum forms above a less negative or positive surface (Guernsey \& Fu, 1970;
Poppe \& Hor\'{a}nyi, 2010; Poppe et al., 2011), consistent with ARTEMIS ion and electron
measurements (Halekas et al., 2011). In the magnetotail lobes, ion reflection and photoelectron
measurements point to positive surface voltages (Harada et al., 2017; Xu et al., 2026).

Crustal magnetic anomalies also affect the electron-reflection signature (Mitchell et al., 2008;
Halekas et al., 2010) and the potentials inferred from reflected energetic neutral atoms (Futaana et
al., 2013). Strong surface fields can distort the loss cone, create nonadiabatic particle
trajectories, and greatly enhance magnetic mirroring with downstream effects on the surface current
balance.

Interpreting these orbital measurements requires keeping three potentials distinct: the spacecraft
potential relative to the local ambient plasma ($S$), the potential of that local plasma relative to
the upstream solar wind, and the material regolith potential, which can sit behind a nonmonotonic
sheath minimum rather than at the reflecting barrier. Building on this framework, we reanalyze all
560 days of Lunar Prospector ER measurements with a count-based likelihood to identify what the loss
cone directly constrains and how sensitive the inferred barriers are to $S$. In particular, we track
how the reflection barrier changes across the terminator while controlling for spacecraft
illumination and magnetic-field orientation, test how local magnetic geometry shifts the apparent
dayside barrier relative to a moving-reflection model, and measure where strong crustal fields limit
bounded retrievals. We find a 13--18 V sunlit-spacecraft terminator drop across 100--$112^{\circ}$
footpoint zenith angle, a dayside geometric dependence of 8.5--11.1 V that exceeds zero-barrier
moving reflection by roughly 10 V below 1000 $\mathrm{km\ s^{-1}}$, and a sharp drop in
bounded-estimate yield over strong mapped crustal fields ($\ge 50$ nT).

\section{Data and Methods}\label{sec:2}

\subsection{Archive, Geometry, and Plasma-Regime Classification}\label{sec:2.1}

We analyze the full three-dimensional electron-flux archive from the Lunar Prospector ER (Mitchell,
2024), spanning all 560 archived days (16 January 1998 to 29 July 1999) from polar orbits near 100
km altitude in the nominal mission and $\sim 30$--40 km in the extended mission. Each acquisition is
a 15-energy-level sweep across 88 angular direction cells covering the full sky and accumulated over
$\sim 2.5$ s (Curtis, 1998). Most acquisitions use the standard energy table starting near 38.6 eV,
whereas a subset of March--July 1999 magnetotail passages used a 7.2 eV low-energy mode that permits
direct calibration of sunlit tail spacecraft potentials (Text S5 and Figure S5).

Ephemerides are computed with SPICE (Acton, 1996) via SpiceyPy (Annex et al., 2020), spacecraft
attitude is reconstructed from the PDS spin-axis table and SPICE Sun direction, and the Moon is
modeled as a sphere of radius $R_M$ = 1737.4 km. Projecting the local magnetic-field vector straight
to the surface defines the footpoint, outward surface normal $\hat{n}$, and surfaceward unit vector
$\hat{d}$ ($\hat{d}\cdot\hat{n}<0$). Regardless of field polarity, pitch angle $\alpha$ is measured
from $\hat{d}$, placing upgoing electrons at $\alpha$ $>$ $90^{\circ}$ and the loss cone near
$\alpha$ = $180^{\circ}$.

With $\hat{s}$ pointing from the Moon toward the Sun, footpoint solar zenith angle is
$\arccos(\hat{s}\cdot\hat{n})$, the acute field-to-Sun-line angle is
$\theta_{BS}=\arcsin\sqrt{1-(\hat{s}\cdot\hat{d})^2}$, and $\hat{s}\cdot\hat{d}>0$ marks Sun-facing
upgoing viewing. For a straight interplanetary field line convecting antisunward at the hourly
upstream OMNI2 speed $V_{\mathrm{sw}}$ (King \& Papitashvili, 2005; Papitashvili \& King, 2020), the
dimensionless geometric factor and signed field-line approach rate are

\begin{equation}
q_{\mathrm{geom}} =
\frac{\hat{s}\cdot\hat{n}-(\hat{s}\cdot\hat{d})(\hat{d}\cdot\hat{n})}
     {|\hat{d}\cdot\hat{n}|},
\qquad Q = q_{\mathrm{geom}} V_{\mathrm{sw}},
\label{eq:1}
\end{equation}

which measures how fast the convecting field line sweeps into the surface along $\hat{d}$ and grows
large at grazing incidence.

Writing $\chi$ for the footpoint solar zenith angle, $\mu_n=|\hat{d}\cdot\hat{n}|$, and
$c=\hat{s}\cdot\hat{d}$, Equation~\ref{eq:1} reduces to $q_{\mathrm{geom}}=\cos\chi/\mu_n+c$ (with
$\theta_{BS}=\arccos|c|$). Zenith angle, magnetic incidence, viewing sign, and approach rate are
therefore algebraically coupled, so no selection holds all four simultaneously; each contrast below
states which quantities are held and which shift (Table S6).

Each acquisition is assigned a large-scale plasma regime based on the lunar position relative to
three empirical boundaries driven by hourly OMNI2 inputs---the magnetopause of Shue et al. (1998),
the bow shock of Je\v{r}\'{a}b et al. (2005), and a hinged neutral sheet (Hapgood, 2007)---all
extrapolated to lunar distance with boundary buffers (Text S1). When an acquisition lacks concurrent
OMNI2 inputs or falls inside one of these buffers, we mark it as ambiguous. These labels are
geometric classifications rather than in-situ plasma identifications, since magnetopause crossings
scatter substantially at lunar distance (Mieth et al., 2019) and the tail varies internally there
(Liuzzo et al., 2022). Spacecraft illumination uses finite-Sun lunar and terrestrial shadow
geometry, rejecting any acquisition that crosses a penumbra during its 2.5 s sweep.

\subsection{Loss-Cone Model}\label{sec:2.2}

At the spacecraft, an electron recorded at detector kinetic energy $E$ (in eV) and surfaceward pitch
angle $\alpha$ sits in local field $B_{\mathrm{sc}}$ and spacecraft potential $S$ (in V) relative to
the local ambient plasma. Letting $\delta V_b$ (in V) be the electrostatic barrier relative to the
spacecraft (negative when repelling electrons), $U_b=\delta V_b+S$ is the barrier relative to the
ambient plasma. Following Halekas et al. (2008) (their Section 5.1), we assume the spacecraft sheath
shifts electron energy by $eS$ while approximately preserving pitch angle because electron gyroradii
exceed the sheath scale, giving ambient kinetic energy $E-eS$.

Writing $e$ for the positive elementary charge and $r=B_{\mathrm{sc}}/B_b$ for the effective
spacecraft-to-barrier magnetic-field strength ratio, stationary, collisionless, adiabatic motion
across a single controlling reflection point (Feldman et al., 1983; Halekas et al., 2002, 2008) lets
incident electrons reach the surface when $\sin^2\alpha<q(E)$, where

\begin{equation}
q(E) = r\frac{E+e\delta V_b}{E-eS}
     = r\left(1+\frac{eU_b}{E-eS}\right).
\label{eq:2}
\end{equation}

At fixed $S$, three features of $q(E)$ separate the parameters: the closing energy $E_0=-e\delta
V_b$ ($q=0$) sets $\delta V_b$ independently of $S$; the high-energy asymptote $q\to r$ sets $r$
(which absorbs residual model mismatch, and which we do not read as a crustal-field measurement);
and the energy slope $dq/d\ln E=-r eU_b E/(E-eS)^2$ widens the cone with energy when $U_b<0$ and
narrows it when $U_b>0$.

Equation~\ref{eq:2} is the single-reflection-point reduction of $q(E)=\min_l [B_{\mathrm{sc}}/B(l)]
[1+eU(l)/(E-eS)]$ along the field line; where $B$ and $U$ vary together, as over crustal anomalies, the
controlling point can shift with energy, so fitted $r\le1$ and $U_b$ are effective parameters rather
than necessarily the regolith voltage.

To avoid distorting low-count telemetry cells with flux-space chi-square fits, we invert the archive
flux calibration to recover the exact detector count or integer count interval encoded by the 8-bit
telemetry scheme (Curtis, 1998) and fit the returning hemisphere with a negative-binomial (NB2)
count likelihood. We construct a forward model that includes instrument dead time, daily detector
background, empirical latitude and half-detector anode gain corrections, a log-Gaussian energy
response ($\mathrm{FWHM}=0.48\,E$, log-energy width $\sigma$ = 0.202, matching Halekas et al.
(2008)), and a gyrotropic incoming source reconstructed directly from the surfaceward hemisphere
(Text S1; six representative spectra with NB2 quantile residuals and deviance profiles appear in
Figure S1).

For each energy level, we allow a free non-negative filling level (a $\ge 0$) and reflected step (d
$\ge 0$) to absorb further residual model mismatch and let the position of the loss-cone edge---not
its depth---drive the fit. We also include surface-emitted electrons (Halekas et al., 2002, 2008) in
the forward model with an initial energy $\varepsilon_0$ = 3 eV; they are accelerated across
$-\delta V_b$ to detector energy $E=\varepsilon_0-e\delta V_b$ as they approach the
spacecraft---coupling the beam directly to $\delta V_b$ ---and convolved with the instrumental
response. Finally, we adopt a common energy cutoff $E\exp(-4\sigma)>eS_{\mathrm{high}}$ to exclude
spacecraft photoelectrons while keeping the same set of energy rows across all three $S$
evaluations.

Outside the magnetotail, the standard 38.6 eV table begins above the usual sunlit photoelectron
break (Halekas et al., 2008)---the spacecraft is expected to stay below about +20 V---excluding the
direct signature of $S$. Dropping the three lowest channels on the 7.2 eV magnetotail days to mimic
the 38.6 eV table yielded a $\sim 20$ V (19--22 V) median absolute error in spectrum-only $S$
estimates, but that calibration cannot be tested in the solar wind, where the 7.2 eV mode was never
run. Rather than fitting $S$ per acquisition or omitting it, we evaluate every acquisition at three
stated potentials ($S_{\mathrm{low}}$, $S_{\mathrm{central}}$, $S_{\mathrm{high}}$) determined
solely by illumination and plasma regime (Table~\ref{tab:1}), providing a basic sensitivity band for
our inferred potentials. Because the shadow band is calibrated only in the tail lobes and hot plasma
outside them can charge the spacecraft below $-50$ V, we report plasma-relative $U_b$ in sunlight,
spacecraft-relative $\delta V_b$ in shadow, and shadowed $U_b$ in the tail lobe only.

For each value $S$ takes, we profile the summed row log-likelihood over $r\in(0,1]$ and beam
amplitude across a $-20,$ 000 to +2,000 V barrier grid plus the positive-ridge limit, refining the
optimum with bounded Powell optimization. Nominal 95\% ($\chi_1^2$) profile-likelihood confidence
sets distinguish bounded point estimates from open bounds whenever the likelihood remains flat to a
grid limit.

\begin{table}[tbp]
\centering
\caption{Low, Central, and High Spacecraft-Potential ($S$) Sensitivity Table}
\label{tab:1}
\small
\begin{tabularx}{\linewidth}{@{}p{.26\linewidth}c>{\raggedright\arraybackslash}X@{}}
\toprule
Spacecraft illumination and region & $S_{\mathrm{low}}/S_{\mathrm{cen}}/S_{\mathrm{high}}$ (V) & Basis and scope \\
\midrule
Sunlit, magnetotail (lobe, plasma sheet, tail-boundary ambiguity) & $27/45/67$ &
Calibrated 16th/50th/84th percentiles of sunlit photoelectron breaks on the 7.2 eV magnetotail days, conditional on break energy $=S$ (Halekas et al., 2008). \\[3pt]
Sunlit, solar wind, magnetosheath, bow-shock or missing-driver ambiguity & $0/5/20$ &
Assumed sensitivity span covering THEMIS magnetosheath potentials of 5--6 V (McFadden et al., 2008, Section~2.5) and the $+10$ V Lunar Prospector solar-wind value (Halekas, Poppe, Delory, et al., 2012). \\[3pt]
Shadowed, all regions & $-50/2/4$ &
Central/high from sunlit-to-shadow tail-lobe continuity (0.7--3.6 V); low $-50$ V spans the $\sim-40$ V shadow median from Figure~6 of Halekas et al. (2008). Shadowed $U_b$ reported in the tail lobe only. \\
\bottomrule
\end{tabularx}
\end{table}

\section{Results}\label{sec:3}

Across the 560-day archive, we obtain bounded barrier estimates at central $S$ and the 95\% profile
level for 62.3\% of all acquisitions, or 95.0\% of analyzed acquisitions (Text S1 and Table S1). A
lack of straight-line magnetic connection to the lunar surface excludes 30.8\% of acquisitions,
whereas fewer than 0.1\% fail to converge, and the remaining 5.0\% of analyzed acquisitions return
open bounds.

Among the bounded $\delta V_b$ estimates, 84.5\% are negative (Table S4), and the median 95\%
profile-range width is 25 V. In synthetic $r=0.80$ forward-model tests (Figure S3), these nominal
95\% ranges achieve 91--94\% coverage. In the archive itself, adjacent fits $\sim 80$ s apart in
nearly identical geometry differ by a median of $\sim 14$ V in sunlight and $\sim 20$ V in shadow
(Text S3).

\subsection{Terminator Transition}\label{sec:3.1}

\begin{figure}[tbp]
\centering
\includegraphics[width=\linewidth]{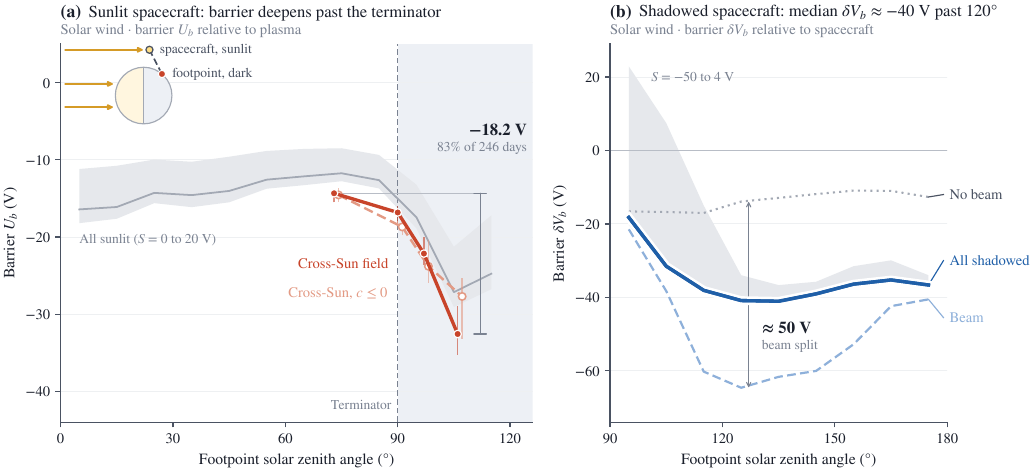}
\caption{Solar-wind electron-reflection barriers across footpoint solar zenith angle. (a) Sunlit-spacecraft
barrier $U_b$ relative to the ambient plasma: full-archive central-$S$ median in $10^{\circ}$ bins
(gray) with its low-to-high $S$ band (0--20 V), and same-day contrasts relative to each day's
60--$86^{\circ}$ median for cross-Sun fields ($\sin\theta_{BS}>0.9$, solid red; dashed red
additionally excludes Sun-facing upgoing viewing, $c=\hat{s}\cdot\hat{d}\le 0$) with 95\%
day-bootstrap confidence intervals. The inset sketches a sunlit spacecraft connected to a dark
footpoint. (b) Shadowed-spacecraft barrier $\delta V_b$ relative to the spacecraft: central $S=2$ V
median (solid blue), low-to-high $S$ band ($-50$ to +4 V), and central-$S$ medians with (dashed) or
without (dotted) a declared surface-electron beam (Text S4).}
\label{fig:1}
\end{figure}

In the solar wind, we keep sunlit-spacecraft $U_b$ separate from shadowed-spacecraft $\delta V_b$ so
that crossing the shadow boundary does not introduce a jump in the reference potential
(Figure~\ref{fig:1}). Binning the measurements into $10^{\circ}$ sections, we see that across the
sunlit dayside, the full-archive central-$S$ median $U_b$ stays flat between $-12$ and $-16$ V. Once
the magnetic footpoint crosses into darkness while Lunar Prospector remains sunlit above the limb,
the median deepens to $-17.5$ V at $95^{\circ}$ and $-27.2$ V at $105^{\circ}$
(Figure~\ref{fig:1}a).

Because dayside barriers also shift with local magnetic-field orientation (Section~\ref{sec:3.2}),
we isolate the terminator drop by comparing footpoints on the same day while restricting the local
field to cross-Sun directions ($\sin\theta_{BS}>0.9$; solid red curve in Figure~\ref{fig:1}a).
Relative to each day's 60--$86^{\circ}$ reference median ($-14.3$ V across the subset), the median
same-day difference is $-2.5$ V at 86--$94^{\circ}$ and $-7.8$ V at 94--$100^{\circ}$, reaching
$-18.2$ V at 100--$112^{\circ}$ (deeper on 83\% of 246 days).

Because $q_{\mathrm{geom}}=\cos\chi/\mu_n+c$, any cross-Sun comparison across the terminator must
let either $Q$ or the viewing sign $c$ change. In the pooled cross-Sun populations, which are not
restricted to paired days, viewing and incidence stay balanced while median $Q$ changes from
positive to negative (Table S6). If we instead hold upgoing viewing away from the Sun ($c\le0$ on
both sides; dashed red curve in Figure~\ref{fig:1}a), the contrast still drops monotonically across
the three bands, reaching $-13.2$ V at 100--$112^{\circ}$ (deeper on 78\% of 204 days), and the drop
persists within broad incidence strata. Restricting $|Q|<100$ $\mathrm{km\ s^{-1}}$ gives $-16.7$ V
on 127 days, but by Equation~\ref{eq:1} that cut reverses the Sun-facing viewing share across the
terminator and leaves only 2 paired days with $c\le0$.

The all-viewing and $c\le0$ contrasts both remain negative across $S=0$, 5, 20 V, under a 20 V
differential-$S$ shift between arms, without the coupled beam, within 2-hour UTC clock windows, and
under 7-day block bootstraps (Table S7). The 100--$112^{\circ}$ drop describes mainly the $\sim 100$
km nominal mission (220 of 246 days). At 30--40 km altitude, the lunar horizon keeps sunlit
spacecraft near the sunward edge of the band, where the 26-day contrast is $-6.3$ V (Text S4).

Once Lunar Prospector enters lunar shadow (Figure~\ref{fig:1}b), the median solar-wind $\delta V_b$
deepens from $-18.2$ V at $95^{\circ}$ to a broad trough near $-41$ V across 120--$140^{\circ}$, and
then relaxes by $\sim 5$ V beyond $155^{\circ}$. This combined curve blends two distinct cohorts: at
120--$130^{\circ}$, acquisitions with a declared surface-electron beam sit at a median $\delta V_b$
of $-64.6$ V, whereas the 39.2\% without a declared beam (39.9\% across all shadowed solar wind;
Table S5) sit at $-13.9$ V, a $\sim 50$ V split that persists into 130--$140^{\circ}$. Lowering $S$
to $-50$ V also shifts shadowed solar-wind $\delta V_b$ shallower near the terminator
(95--$115^{\circ}$).

\subsection{Dayside Field Geometry and Moving Reflection}\label{sec:3.2}

\begin{figure}[tbp]
\centering
\includegraphics[width=\linewidth]{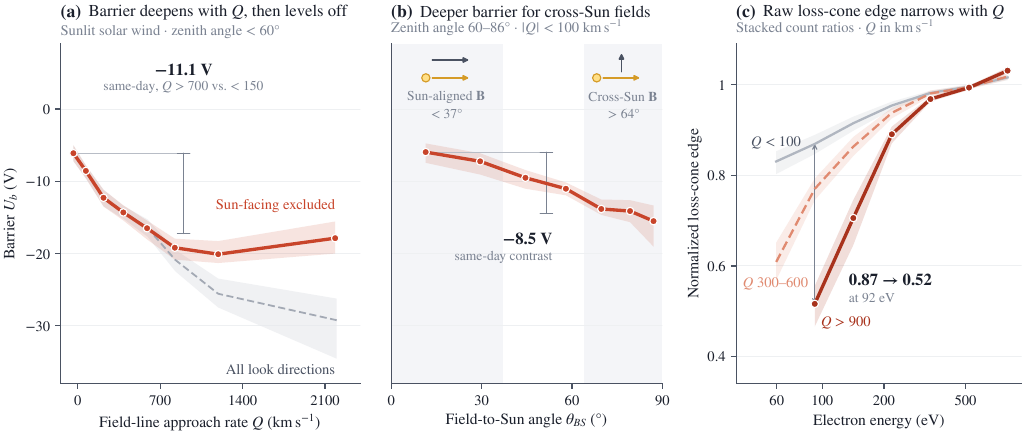}
\caption{Dayside sunlit solar-wind barriers versus local magnetic-field geometry (central $S=5$ V; 95\%
day-bootstrap confidence intervals). (a) Day-weighted median $U_b$ versus field-line approach rate
$Q$ within $60^{\circ}$ of the subsolar point, excluding Sun-facing upgoing viewing
($\hat{s}\cdot\hat{d}>0$, solid red) and keeping all look directions (dashed gray); the bracket
marks the high-versus low-$Q$ same-day contrast. (b) Day-weighted median $U_b$ versus
field-to-Sun-line angle $\theta_{BS}$ at 60--$86^{\circ}$ solar zenith angle for $|Q|<100$
$\mathrm{km\ s^{-1}}$, with the cross-Sun versus Sun-aligned same-day bracket. ($c$) Fit-free
loss-cone edge from stacked upgoing-to-mirrored-incoming count ratios across 175 shared days ($<$
$60^{\circ}$), normalized to each $Q$ group's high-energy edge (Text S4).}
\label{fig:2}
\end{figure}

Across the full sunlit solar-wind sample, the central-$S$ median barrier is $-14.4$ V, spanning
$-15.7$ to $-10.4$ V across $S=0$--20 V. When we stratify these observations by local magnetic-field
geometry, two repeatable dayside dependencies appear (Figure~\ref{fig:2}). Within $60^{\circ}$ of
the subsolar point (Figure~\ref{fig:2}a), keeping all look directions yields a day-weighted median
$U_b$ that deepens from $-6.1$ V at $Q<0$ to $-29.2$ V at $Q\ge1500$ $\mathrm{km\ s^{-1}}$.

Part of that all-direction depth comes from sunward viewing, because acquisitions whose upgoing
hemisphere faces the Sun ($\hat{s}\cdot\hat{d}>0$) show an upgoing-to-incoming excess of 1.4--1.7 at
60--92 eV and read $\sim 5$ V deeper. When we exclude $\hat{s}\cdot\hat{d}>0$, the trend remains:
$U_b$ still deepens to roughly $-20$ V near $Q$ $\approx$ 800--1200 $\mathrm{km\ s^{-1}}$ before
easing to $-17.9$ V at $Q\ge1500$ $\mathrm{km\ s^{-1}}$. In matched same-day comparisons of high
($Q>700$) versus low ($Q<150$ $\mathrm{km\ s^{-1}}$) approach rate, high-$Q$ barriers read a median
11.1 V deeper when we exclude Sun-side upgoing viewing (deeper on 89\% of 173 paired days), and 14.2
V deeper when we keep all look directions.

On the dayside, this contrast equally compares magnetic incidence angle: 97.9\% of the $Q>700$
sample has $\mu_n<0.5$, compared with 2.3\% of the $Q<150$ sample (Table S6), so we cannot separate
approach rate from incidence here. With Sun-side viewing excluded, the contrast ranges from $-12.8$
to $-8.4$ V across $S=0$, 5, 20 V on the common sample, and it persists without the beam, within
2-hour clock windows, and across both orbital altitude phases (Table S7).

The barrier also depends on field orientation relative to the Sun line when we restrict the approach
rate. Holding $|Q|<100$ $\mathrm{km\ s^{-1}}$ at 60--$86^{\circ}$ solar zenith angle
(Figure~\ref{fig:2}b), the day-weighted median deepens monotonically with $\theta_{BS}$, from $-6.0$
V at $<$ $20^{\circ}$ to $-15.5$ V at 84--$90^{\circ}$. In matched same-day pairs, cross-Sun fields
($>$ $64^{\circ}$, $\sin\theta_{BS}>0.9$) sit a median 8.5 V deeper than Sun-aligned fields ($<$
$37^{\circ}$, $\sin\theta_{BS}<0.6$), with the deeper sign on 80\% of 128 paired days. By
Equation~\ref{eq:1}, these two arms also differ in median incidence and zenith angle. The negative
contrast persists when we exclude Sun-facing viewing ($c\le0$), within broad incidence strata and
zenith-angle sub-bands, across orbital altitudes, without the beam, and across $S$ settings, where
it ranges from $-9.2$ to $-6.5$ V (Table S7).

We see the same $Q$ shift without running the loss-cone fitter. When we stack raw gain-referenced
upgoing-to-mirrored-incoming count ratios across 175 shared days (Figure~\ref{fig:2}c and Text S4),
the normalized half-depth edge at 92 eV shifts inward from 0.87 for $Q<100$ $\mathrm{km\ s^{-1}}$ to
0.77 for 300--600 and 0.52 for $> 900$ $\mathrm{km\ s^{-1}}$. This check is independent of the
barrier estimator, although it still shares its calibration, background subtraction, and source
reconstruction.

\begin{figure}[tbp]
\centering
\includegraphics[width=\linewidth]{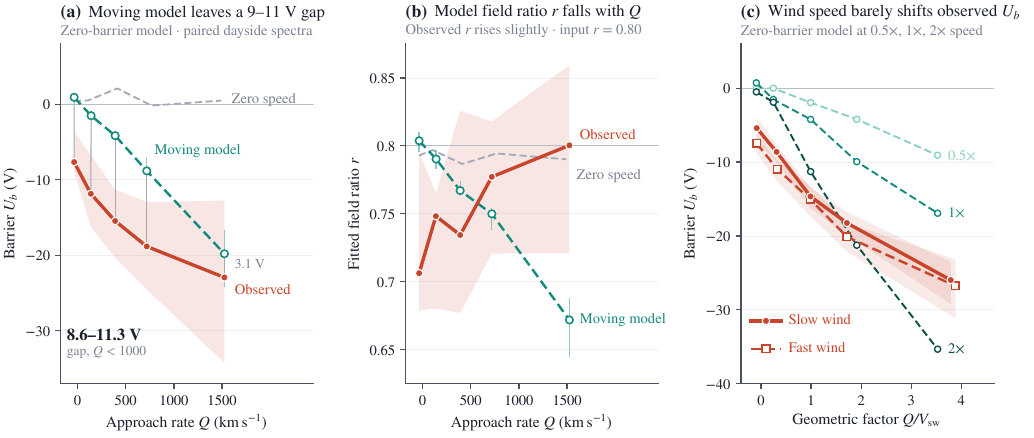}
\caption{Zero-barrier de Hoffmann--Teller moving-reflection simulation versus paired observed fits (488
near-noon sunlit solar-wind acquisitions across 49 days, central $S=5$ V; 95\% day-bootstrap
confidence intervals). (a) Group-median $U_b$ across five $Q$ groups for observations (red),
zero-barrier moving reflection with fixed input magnetic-field strength ratio $r=0.80$ (dashed
green), and zero-speed controls (dashed gray, 9-day subset), with vertical bars marking group-median
offsets (8.6--11.3 V below 1000 $\mathrm{km\ s^{-1}}$; paired base-level medians are $-8.0$ to
$-10.5$ V). (b) Corresponding fitted magnetic-field strength ratios $r$. ($c$) Solar-wind speed
scaling against $q_{\mathrm{geom}}=Q/V_{\mathrm{sw}}$: simulations at 0.5$\times$, 1$\times$, and
2$\times$ hourly OMNI speed (16 highest-$Q$ bases across 9 days) compared with archive fits in slow
($< 380$ $\mathrm{km\ s^{-1}}$) and fast ($> 450$ $\mathrm{km\ s^{-1}}$) wind (Text S4).}
\label{fig:3}
\end{figure}

To test how much of the approach-rate trend comes from adiabatic reflection off a moving surface in
the local de Hoffmann--Teller frame (de Hoffmann \& Teller, 1950; Halekas, Poppe, Delory, et al.,
2012; Halekas, Poppe, Farrell, et al., 2012), we simulated zero-barrier reflection ($U_b$ = 0, fixed
$r=0.80$, no beam; Text S4) on 488 paired near-noon bases across five $Q$ groups
(Figure~\ref{fig:3}). Even without an electric barrier, moving reflection produces a negative trend
with $Q$ (Figure~\ref{fig:3}a). When we evaluate observed-minus-model differences directly on paired
bases, the medians are $-8.0$, $-10.4$, $-10.5$, and $-10.3$ V across the four groups below 1000
$\mathrm{km\ s^{-1}}$, with 95\% day-bootstrap confidence intervals (CIs) spanning $-15.7$ to $-1.9$
V (none including zero). At $Q<0$, the simulation turns positive (+0.9 V), while the observations
stay at $-7.6$ V.

Above 1000 $\mathrm{km\ s^{-1}}$, the observations are consistent with the tested model within the
broad statistical uncertainty: the model median is $-19.8$ V and the observed median is $-22.9$ V,
with a paired median difference of 0.0 V (CI $-12.4$ to +17.2 V). Removing the coupled beam leaves
the paired residual negative below 1000 $\mathrm{km\ s^{-1}}$ and shifts the highest-group paired
residual to $-8.4$ V ($-18.7$ to +4.9 V). Restricting the 488 bases to non-Sun-facing viewing
($c\le0$) preserves the residual below 1000 $\mathrm{km\ s^{-1}}$ with or without the beam, while
bringing the highest-group medians close to the model (Text S4).

We check the fixed-ratio model in two further ways. First, we look at the fitted magnetic-field
strength ratio $r$ (Figure~\ref{fig:3}b). Starting from fixed input $r=0.80$, the frame
transformation drives simulated fitted $r$ downward with $Q$, from 0.804 to 0.672, whereas observed
$r$ rises slightly from 0.71 to 0.80, giving a paired highest-group difference of +0.168 (CI +0.078
to +0.186). Because a true $r$ varying with geometry could produce the same divergence, this
separates observations from the fixed-ratio implementation only.

Second, we test how the barrier responds to solar-wind speed at fixed $q_{\mathrm{geom}}$
(Figure~\ref{fig:3}c and Text S4). Scaling solar-wind speed to 0.5$\times$ and 2$\times$ on 16
highest-$Q$ bases holds $q_{\mathrm{geom}}$ fixed while shifting the simulated median from $-9.1$ to
$-35.3$ V. In the archive at $q_{\mathrm{geom}}>2.5$, slow ($< 380$ $\mathrm{km\ s^{-1}}$; $n=1$,883
on 143 days) and fast ($> 450$ $\mathrm{km\ s^{-1}}$; $n=2$,281 on 128 days) wind are separated by a
smaller factor-of-1.40 speed ratio, for which local interpolation of those scaled bases implies a
5--8 V deepening. However, the observed fast-minus-slow medians differ by $-0.8$ V (joint 95\%
day-bootstrap CI $-5.3$ to +4.0 V), and the difference stays consistent with zero when we exclude
Sun-side viewing.

Beyond these model checks, observed dayside loss cones are broader than simulated adiabatic edges
and fill progressively toward low energy, reaching an inside-to-outside count ratio of 50\% at 92 eV
and 79\% at 60 eV in an unstratified dayside stack (Text S4). Sunlit beam declarations also
frequently fail to track the loss-cone barrier (Figure S4).

\subsection{Plasma Regimes, Benchmark, and Crustal Fields}\label{sec:3.3}

\begin{figure}[tbp]
\centering
\includegraphics[width=\linewidth]{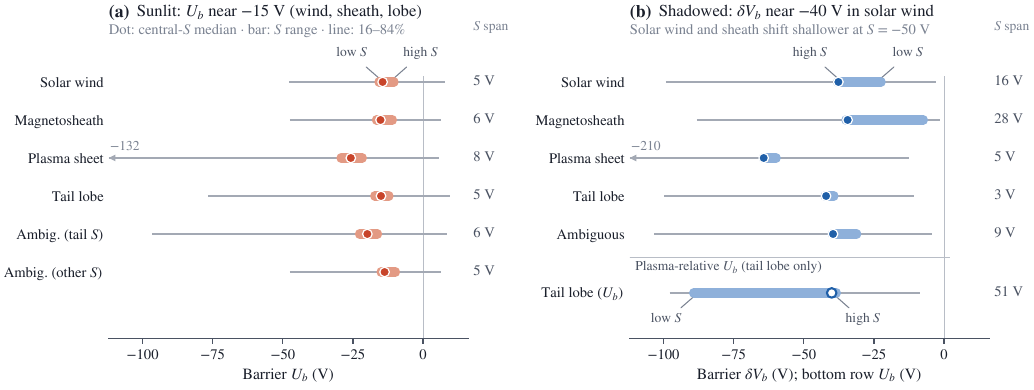}
\caption{Electron-reflection barriers across plasma regions and assumed spacecraft-potential ($S$)
sensitivity (Table~\ref{tab:1}). Dots show central-$S$ medians, thick bars span low to high $S$
(spans listed at right), and thin whiskers show 16--84\% across-acquisition spreads (clipped
plasma-sheet lower whiskers reach $-132$ V in sunlight and $-210$ V in shadow). (a)
Sunlit-spacecraft barrier $U_b$ relative to the ambient plasma. (b) Shadowed-spacecraft barrier
$\delta V_b$ relative to the spacecraft (low $S$ on the right since $\delta V_b=U_b-S$); below the
divider, the open dot shows shadowed tail-lobe $U_b$. Sample sizes appear in Table~\ref{tab:2}.}
\label{fig:4}
\end{figure}

In sunlight, central-$S$ medians of $U_b$ cluster near $-14$ to $-15$ V across the solar wind
($-14.4$ V), magnetosheath ($-15.2$ V), and tail lobe ($-15.0$ V). The plasma sheet has a deeper
median of $-25.8$ V and a long negative tail, with a 16th percentile of $-132$ V
(Figure~\ref{fig:4}a and Table~\ref{tab:2}). Across every sunlit regime, stepping $S$ across its
full 20 V or 40 V range shifts regional median $U_b$ by 5--8 V (Table~\ref{tab:2}) and
per-acquisition $U_b$ (for acquisitions that are Located at both ends) by a median of 3.5--6.2 V
(Table S2), because $S$ largely cancels once the high-energy curvature of the loss cone constrains
the fit.

\begin{table}[tbp]
\centering
\caption{Barrier Medians, 16--84\% Spreads, $S$-Table Endpoints, and Flagged-Day Sensitivity by Plasma Region (Bounded Point Estimates, 95\% Level)}
\label{tab:2}
\small
\setlength{\tabcolsep}{2.6pt}
\begin{tabular}{@{}lllrrrrrlrr@{}}
\toprule
Illum. & Qty & Region & $n_{\mathrm{cen}}$ & Days & Low $S$ & Central $S$ & High $S$ & 16--84\% & No-flag & $\Delta_{\mathrm{flag}}$ \\
& & & & & (V) & (V) & (V) & (V) & (V) & (V) \\
\midrule
Sunlit & $U_b$ & Solar wind & 178,304 & 434 & $-15.7$ & $-14.4$ & $-10.4$ & $-47.7$ to +7.9 & $-14.3$ & +0.09 \\
Sunlit & $U_b$ & Magnetosheath & 21,684 & 86 & $-16.6$ & $-15.2$ & $-10.9$ & $-47.5$ to +6.4 & $-15.2$ & $-0.04$ \\
Sunlit & $U_b$ & Plasma sheet & 4,109 & 68 & $-29.2$ & $-25.8$ & $-21.7$ & $-131.6$ to +5.7 & $-25.8$ & 0.00 \\
Sunlit & $U_b$ & Tail lobe & 12,385 & 94 & $-17.2$ & $-15.0$ & $-12.2$ & $-76.7$ to +9.4 & $-15.0$ & 0.00 \\
Sunlit & $U_b$ & Ambig., tail S & 11,019 & 107 & $-22.7$ & $-19.9$ & $-16.3$ & $-96.5$ to +8.6 & $-19.9$ & 0.00 \\
Sunlit & $U_b$ & Ambig., other S & 13,322 & 97 & $-15.0$ & $-13.7$ & $-9.9$ & $-47.4$ to +6.5 & $-13.7$ & +0.03 \\
Shadow & $\delta V_b$ & Solar wind & 73,831 & 357 & $-22.4$ & $-37.7$ & $-38.0$ & $-99.2$ to $-2.8$ & $-37.4$ & +0.31 \\
Shadow & $\delta V_b$ & Magnetosheath & 8,545 & 70 & $-7.4$ & $-34.4$ & $-35.0$ & $-88.1$ to $-1.5$ & $-33.4$ & +0.97 \\
Shadow & $\delta V_b$ & Plasma sheet & 2,138 & 53 & $-59.9$ & $-64.3$ & $-64.4$ & $-210.3$ to $-12.5$ & $-64.3$ & 0.00 \\
Shadow & $\delta V_b$ & Tail lobe & 10,223 & 78 & $-39.3$ & $-42.1$ & $-42.4$ & $-99.8$ to $-10.7$ & $-42.1$ & 0.00 \\
Shadow & $U_b$ & Tail lobe & 10,223 & 78 & $-89.3$ & $-40.1$ & $-38.4$ & $-97.8$ to $-8.7$ & $-40.1$ & 0.00 \\
Shadow & $\delta V_b$ & Ambiguous & 12,872 & 158 & $-31.2$ & $-39.6$ & $-39.8$ & $-103.3$ to $-4.2$ & $-39.6$ & +0.01 \\
\bottomrule
\end{tabular}
\par\smallskip
\begin{minipage}{\linewidth}
\footnotesize Note. ``No-flag'' removes the six background-flagged SEP days (Text S5);
$\Delta_{\mathrm{flag}}=\text{No-flag}-\text{Central }S$.
Shadowed $U_b$ is reported in the tail lobe only.
\end{minipage}
\end{table}

In shadow (Figure~\ref{fig:4}b and Table~\ref{tab:2}), the overall median $\delta V_b$ is $-38.3$ V,
split between acquisitions with and without a declared surface beam ($-57.4$ vs. $-14.0$ V, at
channel-scale resolution of $\sim$$\pm$25\%). Sensitivity to $S$ in shadow varies by plasma regime:
lowering $S$ from +2 V to $-50$ V shifts median $\delta V_b$ shallower by 15 V in the solar wind and
27 V in the magnetosheath, compared with only 3--4 V in the tail lobe and plasma sheet, while
shadowed tail-lobe $U_b$ spans 51 V across $S$. Dropping the six background-flagged SEP days shifts
no regional median by more than 1 V (Table~\ref{tab:2} and Text S5).

We also compare our retrievals against the paired 29 April 1999 magnetotail benchmark of Halekas et
al. (2008) (Text S2, Figure S2, and Table S3). At central $S$, our spacecraft-relative $\delta V_b$
reads 8.8 V deeper ($\Delta$ = $-8.8$ V) in sunlight and 26.8 V shallower (+26.8 V) in shadow,
narrowing to 13.3 V shallower (+13.3 V) for the beam-only shadow reading.

Across the $S$ range, the sunlit spacecraft-relative difference tracks $S$ while $U_b-U_M$ (our
barrier minus their surface potential $U_M$) barely moves, so $S$ accounts for none of the sunlit
plasma-relative offset. In shadow, by contrast, the spacecraft-relative difference stays within
+26.8 to +33.1 V while tail-lobe $U_b-U_M$ moves directly with $S$, accounting for 48.5 V of the
63.0 V central-$S$ offset. At low $S$, which is nearest their spacecraft potential
$U_{\mathrm{SC}}$, our plasma-relative barriers still sit $\sim 15$ V shallower in both
illuminations (+15.2 V sunlit and +14.5 V shadow). The paired comparison does not identify what
produces that remainder and does not serve as an absolute calibration of the retrieval.

\begin{figure}[tbp]
\centering
\includegraphics[width=.56\linewidth]{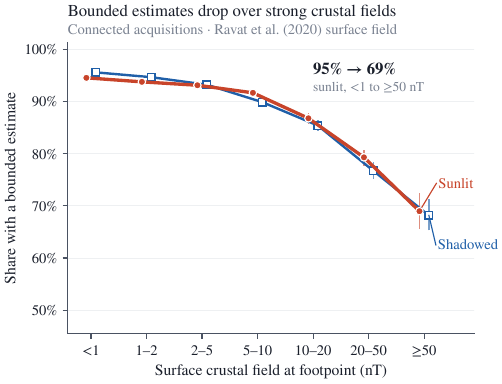}
\caption{Share of nominally connected acquisitions returning a bounded point estimate (central $S$, 95\%
profile level) versus mapped surface crustal magnetic field at the footpoint (Ravat et al., 2020a,
2020b), with 95\% day-bootstrap confidence intervals for sunlit (red circles) and shadowed (blue
squares) spacecraft. Remaining connected acquisitions at $\ge 50$ nT return open bounds or
uninformative spectra (Table S8).}
\label{fig:5}
\end{figure}

Finally, among acquisitions that are nominally connected to the surface by straight-line field
projection, the share yielding a bounded estimate drops smoothly as the mapped surface crustal
magnetic field at the footpoint increases (Ravat et al., 2020a, 2020b). In both sunlight and shadow,
this share falls from 94.5--95.6\% below 1 nT to 68.2--69.0\% at $\ge 50$ nT (Figure~\ref{fig:5}).
Over strong anomalies, those lost point estimates move into open bounds and uninformative spectra,
while the unconnected share beneath the spacecraft barely changes in sunlight (34\% to 35\%) and
falls in shadow (28\% to 21\%).

This drop persists across the solar-wind-only, altitude, and incidence subsets: it is larger at low
altitude than near 100 km, and it is weakest for grazing incidence in shadow. We also reproduce this
drop with the separately processed SELENE/Kaguya 30 km magnetic-anomaly grid (Tsunakawa et al.,
2014; Tsunakawa \& ISAS, 2017) (Text S5 and Table S8).

\section{Discussion}\label{sec:4}

\subsection{Terminator Transition and Wake Reference}\label{sec:4.1}

Because spacecraft illumination and the assumed $S$ band stay fixed across the matched pairs in
Figure~\ref{fig:1}a while local field orientation stays restricted to cross-Sun directions
($\sin\theta_{BS}>0.9$), the post-terminator deepening cannot be created by switching reference
potentials or stepping across the $S$ table. What is held fixed is the assumed $S$: the true
equilibrium potential of a sunlit spacecraft can still drift with ambient density and temperature
toward the wake and is not directly measured here, though even a 20 V differential-$S$ shift between
arms leaves the contrast strongly negative (Table S7). Because $q_{\mathrm{geom}}=\cos\chi/\mu_n+c$,
the magnitude depends on which geometric quantity is controlled---18.2 V with viewing and incidence
balanced and 13.2 V with Sun-facing upgoing viewing excluded---so we take 13--18 V as the
post-terminator deepening (and treat the slow-$|Q|$ cut as a confounded sensitivity check rather
than an independent control, while leaving any altitude dependence at 30--40 km unresolved). Rather
than jumping abruptly at $90^{\circ}$, the matched contrast stays modest across the geometric
terminator and steepens past $100^{\circ}$, which also indicates that part of the apparent
70--$95^{\circ}$ ramp in uncontrolled profiles arises from changing field-line geometry. This
gradual deepening matches lunar charging physics: solar ultraviolet photoemission falls off rapidly
under grazing illumination while directed solar-wind ions and near-isotropic ambient electrons reach
the surface unequally (Stubbs et al., 2014), shifting current balance negative before wake plasma
depletion and electron heating deepen the potential further (Farrell et al., 2007).

In shadow (Figure~\ref{fig:1}b), the spacecraft-relative profile tracks both the $\sim$$-35$ V
nightside average of Halekas et al. (2002) and the wake morphology of Halekas et al. (2008), yet
three qualifications prevent reading it directly as a surface voltage. First, if the local lunar
wake plasma sits at potential $W$ relative to the upstream solar wind, the upstream-referenced
barrier is $U_b+W$. ARTEMIS observations reveal substantial field-aligned wake potential drops (Xu
et al., 2019) that are unmeasured here, so a locally referenced barrier relaxing in deep shadow can
coexist with a deeper upstream-referenced potential. Second, a systematic detection floor compounds
the $\sim 50$ V split between beam-declared and undeclared nightside cohorts. On the 38.6 eV energy
table, barriers below $\sim 35$--40 V in magnitude push both the loss-cone closing energy
$E_0=-e\delta V_b$ (Equation~\ref{eq:2}) and the accelerated beam peak below the lowest channel,
forcing the fit to lean on high-energy curvature above 38.6 eV where $r$ and $\delta V_b$ trade off
more strongly. The undeclared-beam cohort therefore conflates genuinely beam-free passes with
shallow barriers whose beam falls below the lowest channel or the $2\Delta\ell\ge13.0$ declaration
threshold. Third, unmeasured per-acquisition shifts in true spacecraft potential and single-orbiter
mixing of temporal solar-wind fluctuations with spatial structure remain unresolved on any
individual pass, even though multi-day pairing and the 10\% per-day bin cap prevent single events
from dominating the binned curves.

\subsection{Dayside Magnetic-Field Geometry and Limits of Static Adiabatic Interpretation}\label{sec:4.2}

Halekas, Poppe, Delory, et al. (2012) found no significant separation of dayside event classes by
upstream field angles. Stratifying the full archive instead by local field geometry on the same day
exposes repeatable dependencies on both $Q$ and $\theta_{BS}$ (Figure~\ref{fig:2}), mirrored for $Q$
in raw count-ratio edges. Because $q_{\mathrm{geom}}=\cos\chi/\mu_n+c$ couples approach rate,
incidence, viewing sign, and zenith angle, these are associations with local geometry as a whole: on
the dayside, high $Q$ coincides with grazing incidence ($\mu_n<0.5$). The $\theta_{BS}$ association
at restricted $|Q|$ persists within broad $\mu_n$ (supporting sensitivity checks on 29 and 14 days),
zenith-angle, and altitude strata, though disjoint $|c|$ ranges prevent multivariable isolation.
Zero-barrier reflection in the local de Hoffmann--Teller frame with fixed $r=0.80$ is consistent
with the highest-$Q$ group within statistical uncertainty and accounts for part of the trend below
it, yet paired observations remain 8.0--10.5 V deeper below 1000 $\mathrm{km\ s^{-1}}$ (persisting
at $c\le0$ with or without the beam) and do not turn positive at $Q<0$. The wind-speed test is
weaker because the archive's factor-of-1.40 speed contrast implies only a 5--8 V simulated shift and
the direct 44-base comparison is statistically inconclusive (Text S4); taken at face value, the flat
archive contrast suggests the trend tracks the geometric factor more than upstream speed itself.
Separately, although restricting $|Q|=|h\cdot\hat{d}|$ suppresses the parallel moving-reflection
energy shift, the perpendicular frame velocity $|h_\perp|=V_{\mathrm{sw}}\sin\theta_{BS}$ remains
large for cross-Sun fields and still alters $\sin^2\alpha_{\mathrm{HT}}$ in an energy-dependent way;
because the near-noon simulation was not run for 60--$86^{\circ}$ zenith angles, the cross-Sun
versus Sun-aligned contrast at $|Q|<100$ $\mathrm{km\ s^{-1}}$ remains untested against moving-frame
physics.

At the same time, the 8.0--10.5 V remainder is a difference between two fitted quantities rather
than a directly measured potential, neither these conditional contrasts nor the moving-reflection
test establishes an additive decomposition, and the $-5$ to $-7$ V medians in near-aligned,
low-$|Q|$ geometry should be treated strictly as subset fits---not static voltages on the material
regolith. The broad, progressively filled dayside loss cones, the Sun-facing upgoing excess, and the
frequent mismatch between sunlit beam declarations and loss-cone barriers all point beyond a simple
static adiabatic step. Plausible contributors to that residual energy dependence include
nonmonotonic photoelectron sheaths with a negative potential minimum above a less negative or
positive regolith (Guernsey \& Fu, 1970; Poppe \& Hor\'{a}nyi, 2010; Poppe et al., 2011; Halekas et
al., 2011), oblique-field and finite-gyroradius effects demonstrated for the nightside double layer
(Halekas et al., 2003), wave-driven pitch-angle scattering noted in ARTEMIS case studies (Halekas,
Poppe, Farrell, et al., 2012), and low-energy electrons of surface or spacecraft origin.
Consequently, dayside $U_b$ is an apparent electron-reflection barrier---distinct from the positive
anomaly potentials inferred from backscattered energetic neutral atoms (Futaana et al., 2013) and
from photoelectron-derived lobe surface voltages (Xu et al., 2026)---and should be read only as what
the loss cone constrains.

\subsection{Crustal-Field Observability, Uncertainty Definitions, and Method Scope}\label{sec:4.3}

Over strong crustal anomalies, bounded-retrieval yield drops among nominally connected acquisitions
without a matching rise in the unconnected share (Figure~\ref{fig:5}). Because connection here
relies on straight-line projection of the spacecraft magnetic field---which is least reliable over
strong crustal fields---this result does not prove that true magnetic connectivity is unchanged;
rather, it shows that strong mapped fields reduce barrier observability under this
electron-reflectometry model. Magnetic mirroring naturally contributes to that loss of constraint:
stronger surface fields narrow the loss cone and reflect electrons before they reach the surface
regardless of any electric barrier, shrinking the angular shift a barrier creates above cutoff,
while small-scale field gradients and nonadiabatic motion blur the idealized single-barrier edge
(Mitchell et al., 2008; Halekas et al., 2010). Because crustal anomalies selectively filter out
bounded estimates, any global map of retrieved potentials mixes observability with charging
strength. Together with a single orbiter's inability to separate temporal variations from spatial
structure, that sampling bias is why we report stratified contrasts and retrieval yield rather than
a global lunar voltage map.

Four distinct uncertainty and variability measures in Section~\ref{sec:3} and Table~\ref{tab:2} need
to be kept separate. Single-acquisition 95\% profile-likelihood ranges achieve 91--94\% coverage in
interior, fixed-source synthetic scenarios, falling to 84.9\% when

incoming-source scatter is added and to 73.7\% at the $r=1$ boundary (Text S3), and they do not
capture along-track plasma variability over $\sim 80$ s scales. Uncertainty on same-day contrasts
and binned profiles is given by 95\% day-bootstrap confidence intervals, which quantify day-to-day
sampling variability (7-day moving-block bootstraps shift individual confidence limits by up to
$\sim 3$ V, widening the pooled terminator interval from 6.3 to 10.3 V; Table S7) and do not include
calibration or forward-model error. The 16--84\% spreads combine real plasma and track variability
with retrieval noise and model mismatch. Finally, the systematic $S$-table spans sit small enough in
sunlight that offsets between sunlit regions assigned different $S$ bands lie inside systematic
sensitivity and are not read as environmental differences, whereas in shadow the $S$-table
sensitivity grows large in the solar wind, magnetosheath, and tail-lobe $U_b$.

Several structural limits remain in this uniform reduction. The likelihood treats the reconstructed
incoming electron source as exact and spreads the upward surface-electron beam across the
response-averaged loss cone, which is wider than a physical beam, while tying the beam energy
directly to $\delta V_b$ rather than allowing an independent surface potential. Our synthetic
controls test recovery under the forward model itself rather than under broadened loss-cone ramps,
nongyrotropic sources, or geometry-dependent gain errors, so absolute barriers as shallow as $-5$ to
$-7$ V remain below what we can claim to resolve accurately. Shadowed plasma-relative $U_b$ is not
inferred outside the tail lobes, and extreme kilovolt SEP episodes on the six background-flagged
days cannot be constrained (Halekas et al., 2007, 2009).

\section{Conclusions}\label{sec:5}

We have reanalyzed all 560 days of Lunar Prospector ER measurements with a decoded count likelihood,
a coupled surface-electron beam, and an explicit spacecraft-potential sensitivity table. In the
solar wind, keeping the spacecraft sunlit and restricting the local field to cross-Sun directions
isolates a median 18.2 V post-terminator deepening at 100--$112^{\circ}$ footpoint solar zenith
angle (13.2 V with Sun-facing upgoing viewing excluded), primarily characterizing the nominal $\sim
100$ km mission (220 of 246 days) and surviving sensitivity checks across $S$, beam removal, and
temporal aggregation.

On the sunlit dayside, the apparent barrier depends systematically on local magnetic geometry:
excluding Sun-side upgoing viewing, high approach rates (which coincide with grazing incidence) sit
a median 11.1 V deeper than low rates (mirrored by raw count-ratio edges), and cross-Sun fields sit
a median 8.5 V deeper than Sun-aligned fields at restricted approach rate. Zero-barrier
moving-obstacle reflection with a fixed field ratio is consistent with the highest-$Q$ group within
statistical uncertainty, but paired observations remain 8.0--10.5 V deeper below 1000 $\mathrm{km\
s^{-1}}$ (persisting at $c\le0$ with or without the beam), predicted wind-speed scaling is not
detected in the tested archive subsets, and the cross-Sun contrast remains untested.

Over strong mapped crustal magnetic fields ($\ge 50$ nT), bounded-retrieval yield among nominally
connected acquisitions drops from 95\% to 69\%, reproducing across altitude, incidence, and
separately processed Kaguya anomaly-grid checks. Across the mission, local magnetic geometry governs
both the apparent dayside barrier and whether electron reflectometry can constrain a barrier at all.

\section*{Conflict of Interest}

The authors declare there are no conflicts of interest for this manuscript.

\section*{Acknowledgments}

This work was supported by the Korea Institute of Geoscience and Mineral Resources (KIGAM) Basic
Research Project (GP2023-001). Generative artificial intelligence tools assisted with code
refactoring, figure refinement, and manuscript preparation; the authors verified all scientific
analyses, numerical results, and interpretations.

\section*{Open Research}

The calibrated Lunar Prospector Electron Reflectometer three-dimensional electron-flux data
(including embedded local magnetic-field vectors) are archived at the NASA Planetary Data System
(Mitchell, 2024). Hourly upstream solar-wind and interplanetary magnetic-field parameters are
available from the NASA Space Physics Data Facility OMNI2 data set (Papitashvili \& King, 2020). The
surface lunar crustal magnetic-field grid is archived by Ravat et al. (2020b), and the SELENE/Kaguya
30 km magnetic-anomaly grid (\texttt{SLN-L-LMAG-5-MA-GRID-OPTION-V1.0}) is available from the JAXA Data
Archives and Transmission System (Tsunakawa \& ISAS, 2017). Ephemerides rely on NASA NAIF Lunar
Prospector trajectory and generic SPICE kernels (\texttt{lp\_ask\_980111-980531.bsp}, \texttt{lp\_ask\_980601-981031.bsp},
\texttt{lp\_ask\_981101-990331.bsp}, \texttt{lp\_ask\_990401-990730.bsp}, \texttt{lpephemu.bsp}, \texttt{pck00011.tpc}, and \texttt{naif0012.tls})
accessed via SPICE and SpiceyPy (Acton, 1996; Annex et al., 2020), combined with PDS ancillary
spin-axis and detector-latitude tables (\texttt{attitude.tab} and \texttt{theta.tab}) parsed directly by the analysis
package. The frozen analysis software (\texttt{losscone} v1.0.0; package SHA-256 \texttt{4c77ca67c36581af...},
settings digest \texttt{6f1634e96e432c34...}), full-archive output table (\texttt{acquisitions.csv.gz}; SHA-256
\texttt{165051a9a1062df7...}), and publication figure-generation scripts will be deposited in a public Zenodo
repository with persistent DOIs prior to final journal submission.

\section*{References}
\begingroup
\setlength{\parindent}{0pt}
\setlength{\parskip}{4pt}
\raggedright
\small
\hangindent=1.6em Acton, C. H., Jr. (1996). Ancillary data services of NASA's Navigation and Ancillary Information
Facility. Planetary and Space Science, 44 (1), 65--70. doi:
\href{https://doi.org/10.1016/0032-0633(95)00107-7}{\nolinkurl{10.1016/0032-0633(95)00107-7}}

\hangindent=1.6em Annex, A. M., Pearson, B., Seignovert, B., Carcich, B. T., Eichhorn, H., Mapel, J. A.,... Murakami,
S.-y. (2020). SpiceyPy: a Pythonic wrapper for the SPICE toolkit. Journal of Open Source Software, 5
(46), 2050. doi: \href{https://doi.org/10.21105/joss.02050}{\nolinkurl{10.21105/joss.02050}}

\hangindent=1.6em Curtis, D. W. (1998). Lunar Prospector MAG/ER instrument telemetry format. NASA Planetary Data
System. Retrieved from
\href{https://pds-ppi.igpp.ucla.edu/archive1/LP_0009/DOCUMENT/MAGERFMT.PDF}{\nolinkurl{https://pds-ppi.igpp.ucla.edu/archive1/LP_0009/DOCUMENT/MAGERFMT.PDF}}
(Technical document dated May 5, 1998)

\hangindent=1.6em de Hoffmann, F., \& Teller, E. (1950). Magneto-hydrodynamic shocks. Physical Review, 80 (4),
692--703. doi: \href{https://doi.org/10.1103/PhysRev.80.692}{\nolinkurl{10.1103/PhysRev.80.692}}

\hangindent=1.6em Farrell, W. M., Stubbs, T. J., Vondrak, R. R., Delory, G. T., \& Halekas, J. S. (2007). Complex
electric fields near the lunar terminator: The near-surface wake and accelerated dust. Geophysical
Research Letters, 34 (14), L14201. doi:
\href{https://doi.org/10.1029/2007GL029312}{\nolinkurl{10.1029/2007GL029312}}

\hangindent=1.6em Feldman, W. C., Anderson, R. C., Bame, S. J., Gary, S. P., Gosling, J. T., McComas, D. J.,... Hoppe,
M. M. (1983). Electron velocity distributions near the Earth's bow shock. Journal of Geophysical
Research: Space Physics, 88 (A1), 96--110. doi:
\href{https://doi.org/10.1029/JA088iA01p00096}{\nolinkurl{10.1029/JA088iA01p00096}}

\hangindent=1.6em Futaana, Y., Barabash, S., Wieser, M., Lue, C., Wurz, P., Vorburger, A.,... Asamura, K. (2013).
Remote energetic neutral atom imaging of electric potential over a lunar magnetic anomaly.
Geophysical Research Letters, 40 (2), 262--266. doi:
\href{https://doi.org/10.1002/grl.50135}{\nolinkurl{10.1002/grl.50135}}

\hangindent=1.6em Guernsey, R. L., \& Fu, J. H. M. (1970). Potential distribution surrounding a photoemitting plate in
a dilute plasma. Journal of Geophysical Research, 75 (16), 3193--3199. doi:
\href{https://doi.org/10.1029/JA075i016p03193}{\nolinkurl{10.1029/JA075i016p03193}}

\hangindent=1.6em Halekas, J. S., Delory, G. T., Brain, D. A., Lin, R. P., Fillingim, M. O., Lee, C. O.,... Hudson, M.
K. (2007). Extreme lunar surface charging during solar energetic particle events. Geophysical
Research Letters, 34 (2), L02111. doi:
\href{https://doi.org/10.1029/2006GL028517}{\nolinkurl{10.1029/2006GL028517}}

\hangindent=1.6em Halekas, J. S., Delory, G. T., Farrell, W. M., Angelopoulos, V., McFadden, J. P., Bonnell, J. W.,...
Plaschke, F. (2011). First remote measurements of lunar surface charging from ARTEMIS: Evidence for
nonmonotonic sheath potentials above the dayside surface. Journal of Geophysical Research: Space
Physics, 116 (A7), A07103. doi:
\href{https://doi.org/10.1029/2011ja016542}{\nolinkurl{10.1029/2011ja016542}}

\hangindent=1.6em Halekas, J. S., Delory, G. T., Lin, R. P., Stubbs, T. J., \& Farrell, W. M. (2008). Lunar Prospector
observations of the electrostatic potential of the lunar surface and its response to incident
currents. Journal of Geophysical Research: Space Physics, 113 (A9), A09102. doi:
\href{https://doi.org/10.1029/2008JA013194}{\nolinkurl{10.1029/2008JA013194}}

\hangindent=1.6em Halekas, J. S., Delory, G. T., Lin, R. P., Stubbs, T. J., \& Farrell, W. M. (2009). Lunar surface
charging during solar energetic particle events: Measurement and prediction. Journal of Geophysical
Research: Space Physics, 114 (A5), A05110. doi:
\href{https://doi.org/10.1029/2009JA014113}{\nolinkurl{10.1029/2009JA014113}}

\hangindent=1.6em Halekas, J. S., Lillis, R. J., Lin, R. P., Manga, M., Purucker, M. E., \& Carley, R. A. (2010). How
strong are lunar crustal magnetic fields at the surface?: Considerations from a reexamination of the
electron reflectometry technique. Journal of Geophysical Research: Planets, 115 (E3), E03006. doi:
\href{https://doi.org/10.1029/2009je003516}{\nolinkurl{10.1029/2009je003516}}

\hangindent=1.6em Halekas, J. S., Lin, R. P., \& Mitchell, D. L. (2003). Inferring the scale height of the lunar
nightside double layer. Geophysical Research Letters, 30 (21), 2117. doi:
\href{https://doi.org/10.1029/2003GL018421}{\nolinkurl{10.1029/2003GL018421}}

\hangindent=1.6em Halekas, J. S., Mitchell, D. L., Lin, R. P., Hood, L. L., Acu\~{n}a, M. H., \& Binder, A. B. (2002).
Evidence for negative charging of the lunar surface in shadow. Geophysical Research Letters, 29
(10), 77-1--77-4. doi: \href{https://doi.org/10.1029/2001GL014428}{\nolinkurl{10.1029/2001GL014428}}

\hangindent=1.6em Halekas, J. S., Poppe, A., Delory, G. T., Farrell, W. M., \& Hor\'{a}nyi, M. (2012). Solar wind
electron interaction with the dayside lunar surface and crustal magnetic fields: Evidence for
precursor effects. Earth, Planets and Space, 64 (2), 73--82. doi:
\href{https://doi.org/10.5047/eps.2011.03.008}{\nolinkurl{10.5047/eps.2011.03.008}}

\hangindent=1.6em Halekas, J. S., Poppe, A. R., Farrell, W. M., Delory, G. T., Angelopoulos, V., McFadden, J. P.,...
Ergun, R. E. (2012). Lunar precursor effects in the solar wind and terrestrial magnetosphere.
Journal of Geophysical Research: Space Physics, 117 (A5), A05101. doi:
\href{https://doi.org/10.1029/2011JA017289}{\nolinkurl{10.1029/2011JA017289}}

\hangindent=1.6em Hapgood, M. (2007). Modelling long-term trends in lunar exposure to the Earth's plasmasheet. Annales
Geophysicae, 25 (9), 2037--2044. doi:
\href{https://doi.org/10.5194/angeo-25-2037-2007}{\nolinkurl{10.5194/angeo-25-2037-2007}}

\hangindent=1.6em Harada, Y., Poppe, A. R., Halekas, J. S., Chamberlin, P. C., \& McFadden, J. P. (2017).
Photoemission and electrostatic potentials on the dayside lunar surface in the terrestrial
magnetotail lobes. Geophysical Research Letters, 44 (11), 5276--5282. doi:
\href{https://doi.org/10.1002/2017gl073419}{\nolinkurl{10.1002/2017gl073419}}

\hangindent=1.6em Je\v{r}\'{a}b, M., N\v{e}me\v{c}ek, Z., \v{S}afr\'{a}nkov\'{a}, J., Jel\'{\i}nek, K., \& M\v{e}rka,
J. (2005). Improved bow shock model with dependence on the IMF strength. Planetary and Space
Science, 53 (1--3), 85--93. doi:
\href{https://doi.org/10.1016/j.pss.2004.09.032}{\nolinkurl{10.1016/j.pss.2004.09.032}}

\hangindent=1.6em King, J. H., \& Papitashvili, N. E. (2005). Solar wind spatial scales in and comparisons of hourly
Wind and ACE plasma and magnetic field data. Journal of Geophysical Research: Space Physics, 110
(A2), A02104. doi: \href{https://doi.org/10.1029/2004JA010649}{\nolinkurl{10.1029/2004JA010649}}

\hangindent=1.6em Liuzzo, L., Poppe, A. R., \& Halekas, J. S. (2022). A statistical study of the Moon's magnetotail
plasma environment. Journal of Geophysical Research: Space Physics, 127 (4), e2022JA030260. doi:
\href{https://doi.org/10.1029/2022JA030260}{\nolinkurl{10.1029/2022JA030260}}

\hangindent=1.6em Manka, R. H. (1973). Plasma and potential at the lunar surface. In R. J. L. Grard (Ed.), Photon and
particle interactions with surfaces in space (Vol. 37, pp. 347--361). Dordrecht: Springer
Netherlands. doi:
\href{https://doi.org/10.1007/978-94-010-2647-5_22}{\nolinkurl{10.1007/978-94-010-2647-5_22}}

\hangindent=1.6em McFadden, J. P., Carlson, C. W., Larson, D., Ludlam, M., Abiad, R., Elliott, B.,... Angelopoulos, V.
(2008). The THEMIS ESA plasma instrument and in-flight calibration. Space Science Reviews, 141
(1--4), 277--302. doi:
\href{https://doi.org/10.1007/s11214-008-9440-2}{\nolinkurl{10.1007/s11214-008-9440-2}}

\hangindent=1.6em Mieth, J. Z. D., Fr\"{u}hauff, D., \& Glassmeier, K.-H. (2019). Statistical analysis of magnetopause
crossings at lunar distances. Annales Geophysicae, 37 (2), 163--169. doi:
\href{https://doi.org/10.5194/angeo-37-163-2019}{\nolinkurl{10.5194/angeo-37-163-2019}}

\hangindent=1.6em Mitchell, D. L. (2024). Lunar Prospector ER 3-D electron flux data collection. NASA Planetary Data
System. (Version 1.0 [Data set]) doi:
\href{https://doi.org/10.17189/ze5j-k897}{\nolinkurl{10.17189/ze5j-k897}}

\hangindent=1.6em Mitchell, D. L., Halekas, J. S., Lin, R. P., Frey, S., Hood, L. L., Acu\~{n}a, M. H., \& Binder, A.
(2008). Global mapping of lunar crustal magnetic fields by Lunar Prospector. Icarus, 194 (2),
401--409. doi:
\href{https://doi.org/10.1016/j.icarus.2007.10.027}{\nolinkurl{10.1016/j.icarus.2007.10.027}}

\hangindent=1.6em Papitashvili, N. E., \& King, J. H. (2020). OMNI hourly data set. NASA Space Physics Data Facility.
([Data set]) doi: \href{https://doi.org/10.48322/1shr-ht18}{\nolinkurl{10.48322/1shr-ht18}}

\hangindent=1.6em Poppe, A., Halekas, J. S., \& Hor\'{a}nyi, M. (2011). Negative potentials above the day-side lunar
surface in the terrestrial plasma sheet: Evidence of nonmonotonic potentials. Geophysical Research
Letters, 38 (2), L02103. doi:
\href{https://doi.org/10.1029/2010gl046119}{\nolinkurl{10.1029/2010gl046119}}

\hangindent=1.6em Poppe, A., \& Hor\'{a}nyi, M. (2010). Simulations of the photoelectron sheath and dust levitation on
the lunar surface. Journal of Geophysical Research: Space Physics, 115 (A8), A08106. doi:
\href{https://doi.org/10.1029/2010JA015286}{\nolinkurl{10.1029/2010JA015286}}

\hangindent=1.6em Ravat, D., Purucker, M. E., \& Olsen, N. (2020a). Lunar magnetic field models from Lunar Prospector
and SELENE/Kaguya along-track magnetic field gradients. Journal of Geophysical Research: Planets,
125 (7), e2019JE006187. doi:
\href{https://doi.org/10.1029/2019JE006187}{\nolinkurl{10.1029/2019JE006187}}

\hangindent=1.6em Ravat, D., Purucker, M. E., \& Olsen, N. (2020b). New magnetic field models of the Moon. University
of Kentucky Libraries. ([Data set]) doi:
\href{https://doi.org/10.13023/9wpe-tt68}{\nolinkurl{10.13023/9wpe-tt68}}

\hangindent=1.6em Shue, J.-H., Song, P., Russell, C. T., Steinberg, J. T., Chao, J. K., Zastenker, G.,... Kawano, H.
(1998). Magnetopause location under extreme solar wind conditions. Journal of Geophysical Research:
Space Physics, 103 (A8), 17691--17700. doi:
\href{https://doi.org/10.1029/98JA01103}{\nolinkurl{10.1029/98JA01103}}

\hangindent=1.6em Stubbs, T. J., Farrell, W. M., Halekas, J. S., Burchill, J. K., Collier, M. R., Zimmerman, M. I.,...
Pfaff, R. F. (2014). Dependence of lunar surface charging on solar wind plasma conditions and solar
irradiation. Planetary and Space Science, 90, 10--27. doi:
\href{https://doi.org/10.1016/j.pss.2013.07.008}{\nolinkurl{10.1016/j.pss.2013.07.008}}

\hangindent=1.6em Tsunakawa, H., \& ISAS. (2017). SELENE magnetic anomaly grid data (extended phase), version 1.0
(SLN-L-LMAG-5-MA-GRID-OPTION-V1.0). JAXA Data Archives and Transmission System (DARTS). Retrieved
from
\href{https://darts.isas.jaxa.jp/en/datasets/darts:sln-l-lmag-5-ma-grid-option-v1.0}{\nolinkurl{https://darts.isas.jaxa.jp/en/datasets/darts:sln-l-lmag-5-ma-grid-option-v1.0}}
([Data set])

\hangindent=1.6em Tsunakawa, H., Takahashi, F., Shimizu, H., Shibuya, H., \& Matsushima, M. (2014). Regional mapping
of the lunar magnetic anomalies at the surface: Method and its application to strong and weak
magnetic anomaly regions. Icarus, 228, 35--53. doi:
\href{https://doi.org/10.1016/j.icarus.2013.09.026}{\nolinkurl{10.1016/j.icarus.2013.09.026}}

\hangindent=1.6em Whipple, E. C. (1981). Potentials of surfaces in space. Reports on Progress in Physics, 44 (11),
1197--1250. doi:
\href{https://doi.org/10.1088/0034-4885/44/11/002}{\nolinkurl{10.1088/0034-4885/44/11/002}}

\hangindent=1.6em Xu, S., Poppe, A. R., Halekas, J. S., Mitchell, D. L., McFadden, J. P., \& Harada, Y. (2019).
Mapping the lunar wake potential structure with ARTEMIS data. Journal of Geophysical Research: Space
Physics, 124 (5), 3360--3377. doi:
\href{https://doi.org/10.1029/2019JA026536}{\nolinkurl{10.1029/2019JA026536}}

\hangindent=1.6em Xu, S., Poppe, A. R., Harada, Y., \& Chamberlin, P. C. (2026). Lunar dayside surface potentials in
the terrestrial magnetotail inferred from comparing observed and modeled photoelectrons. Geophysical
Research Letters, 53 (15), e2026GL123954. doi:
\href{https://doi.org/10.1029/2026gl123954}{\nolinkurl{10.1029/2026gl123954}}
\endgroup

\end{document}